\documentclass{aa}
\usepackage{graphicx}
\usepackage{txfonts}
\usepackage{bm}
\usepackage[hidelinks]{hyperref}
\newcommand{\dm}{\mathrm{DM}}
\newcommand{\sfr}{\mathrm{SFH}}
\AddToHook{cmd/maketitle/after}{\nolinenumbers}
\AddToHook{cmd/appendix/after}{\nolinenumbers}

\begin{document}
	\title{Constraints on the Intrinsic Energy Distribution, Cosmic Evolution, and Milky Way Halo Dispersion Measure of Fast Radio Bursts}
	
	\author{Qing-Zhen Lei\inst{1}
		\and Can-Min Deng\inst{1}\corrauth{dengcm@gxu.edu.cn}
		\and Hou-Jun L\"{u}\inst{1}
	}
	
	\institute{Guangxi Key Laboratory for Relativistic Astrophysics,
		Department of Physics, Guangxi University,
		Nanning 530004, China}
	
	\titlerunning{FRB energy distribution, cosmic evolution, and Galactic halo DM}
	\authorrunning{Lei et al.}
	
	\date{}
	
	\abstract{Fast radio bursts (FRBs) are millisecond duration cosmological radio transients whose physical origins remain unresolved. In this work, we characterize the intrinsic energy distribution and cosmic evolution of the FRB population using the second CHIME/FRB catalog. To strengthen constraints on the dispersion measure (DM) budget along FRB sightlines, especially, the contributions from the host galaxy and the Milky Way halo, we further incorporate a complementary sample of 155 FRBs with spectroscopically confirmed redshifts. We find that the Schechter function is statistically preferred, with a power-law index of $\gamma=-1.84^{+0.07}_{-0.06}$ and a characteristic cutoff energy of $E_{\rm c}=6.8^{+3.0}_{-2.0}\times10^{41}\ \mathrm{erg}$. The corresponding local volumetric event rate is $\Phi_0(>10^{39}\ \mathrm{erg})=1.3^{+0.2}_{-0.2}\times10^5\ \mathrm{Gpc^{-3}\,yr^{-1}}$. By considering the redshift evolution models, the cosmic star formation history is preferred, without a significant evidence for additional rate evolution, a substantial delay relative to the star formation history, or a evolution of the characteristic burst energy with redshift. The characteristic host galaxy DM scale is constrained to $142^{+21}_{-21}\ \mathrm{pc\,cm^{-3}}$, while the Milky Way halo contribution is constrained to $32^{+9}_{-12}\ \mathrm{pc\,cm^{-3}}$. These results are in broad agreement with those derived from the first CHIME/FRB catalog.}
	
	\keywords{Radio transient sources (2008)--Star formation (1569)}
	
	\maketitle
	
	\section{Introduction\label{sec:intro}}
	Fast radio bursts (FRBs) are millisecond duration radio transients of extragalactic origin, characterized by extremely high brightness temperatures and a broad range of observed dispersion measures (DMs) and burst energetics \citep{2007Lorimer,2013Thornton,2019Cordes,2023Zhang}. Despite substantial progress in the localization of FRBs and the identification of their host galaxies, the physical origins of the population and its evolutionary history remain incompletely understood. Statistical studies of the FRB population provide a complementary means of addressing these questions by constraining the intrinsic burst energy distribution, the cosmic event rate history, and their possible evolution with redshift. These population properties are closely related to the underlying progenitor population and its formation and evolution, and therefore provide important clues to the physical mechanisms responsible for FRBs.
	
	The first CHIME/FRB catalog has enabled a number of population studies aimed at characterizing the intrinsic energy distribution and cosmic evolution of FRBs \citep{2022James,2023Shin,2024A&A...690A.377W,2025A&A...698A.127M}. These analyses have explored different prescriptions for the energy distribution and event rate history, and have provided increasingly sophisticated treatments of the instrumental selection effects. In our previous work, \citet{2025Lei}, we applied an injection based forward modeling framework to systematically investigate the FRB population using the first CHIME/FRB catalog. By modeling the observed two dimensional signal-to-noise ratio (S/N) and DM distribution, we accounted for the survey selection effects and jointly constrained the intrinsic energy distribution and cosmic event rate history. We found that a Schechter function provides a preferred description of the energy distribution, while the inferred event rate evolution is broadly consistent with the cosmic star-formation history (SFH) within the models considered. We also found no significant evidence for redshift evolution of the characteristic burst energy. These results established a baseline for the global FRB population, although the limited sample size of Catalog~1 left room for further tests with a substantially larger data set.

	
	The second CHIME/FRB catalog (hereafter Catalog~2; \citealt{2026Chime}) offers an opportunity to revisit these population constraints with considerably improved statistics. Its larger sample allows a more stringent examination of the intrinsic energy distribution and cosmic event rate history, and of whether the conclusions drawn from Catalog 1 remain consistent with the expanded data set. A reliable inference of these population properties also requires an adequate description of the observed DM distribution. The DM of an FRB contains contributions from the Milky Way interstellar medium, the Galactic halo, the intergalactic medium, and the host galaxy. While the DM distribution provides statistical information about the distance distribution of FRBs, its interpretation depends on the assumed contributions from these different components. In particular, uncertainties in the host galaxy DM distribution can propagate into the inferred population properties when individual FRB redshifts are unavailable. This is especially relevant to population inference, in which the DM distribution is modeled jointly with the intrinsic energy distribution and cosmic event rate history, and parameter covariances can affect the resulting constraints.
	
	The availability of FRBs with measured redshifts provides an additional means of constraining the DM distribution and reducing these degeneracies. For a redshift known sample, the observed DM can be modeled in relation to the expected cosmological contribution, allowing the statistical properties of the host galaxy DM to be more effectively constrained. Such information is particularly valuable for population analyses, as the host DM distribution can be coupled to the slope of the intrinsic energy function, and the resulting constraints on this slope can, in turn, affect the inferred event rate density. Incorporating redshift information therefore provides an important complementary constraint on the DM model, helping to anchor the host galaxy contribution and improve the inference of the intrinsic FRB population. The Galactic halo contribution, $\mathrm{DM}_{\mathrm{halo}}$, is also an important component of this DM decomposition and remains subject to considerable uncertainty. Previous studies have investigated the Galactic halo DM using FRB observations, ranging from constraints based on the DM distribution of high-Galactic-latitude bursts \citep{Cook2023ApJ} to population-based analyses of the DM--redshift relation \citep{Hoffmann2026PASA}, as well as constraints from individual nearby FRBs \citep{Ravi2025AJ}. Together, these studies demonstrate the potential of FRBs to probe the ionized circumgalactic medium of the Milky Way, while highlighting the importance of sample size, redshift information, and the adopted Galactic ISM model in interpreting the observed DMs.

	In this work, we extend our population analysis to the second CHIME/FRB catalog and incorporate a complementary sample of FRBs with measured redshifts to jointly investigate the global FRB population and the DM contributions along FRB sightlines. We employ the injection based forward modeling framework to analyze Catalog~2 data as in \citet{2025Lei}, modeling their two-dimensional S/N--DM distribution to constrain the intrinsic energy distribution and cosmic event rate history. The observed DM distribution also provides statistical constraints on $\mathrm{DM}_{\mathrm{halo}}$ through the population likelihood. We further incorporate a sample of 155 FRBs with measured redshifts, whose DM--redshift relation provides complementary information on the Galactic halo contribution and the host galaxy DM distribution. The two likelihoods are combined to jointly constrain the population properties and the DM related parameters, including $\mathrm{DM}_{\mathrm{halo}}$, the host galaxy DM distribution, and the scatter in the cosmic DM. By examining the constraints from the two samples separately and in combination, we investigate the consistency of their inferences and the extent to which redshift information improves the constraints on the FRB population and the Galactic halo DM.

	\section{Data and Models} \label{sec:DataMethod}
	\subsection{Data Set and Population--Inference Framework}
	
	In this work, we used the second CHIME/FRB catalog\footnote{The data products are provided at \url{https://www.chime-frb.ca/catalog}.}\citep[hereafter Catalog~2;][]{2026Chime}. To minimize residual selection effects, we perform a selection on the Catalog~2 sample and exclude the following events from our analysis.
	\begin{enumerate}
		\item Events detected during the pre-commissioning phase, during periods of low sensitivity, or on days when software upgrades were performed.
		\item Bursts detected in the far sidelobes, where the beam response is highly chromatic and poorly constrained.
		\item Events with $\mathrm{DM}<1.5\max (\mathrm{DM}_\mathrm{NE2025},\mathrm{DM}_\mathrm{YMW16})$
		\item Events with $\mathrm{DM}< 100 \,\mathrm{pc\, cm^{-3}}$
		\item Events with bonsai S/N $< 12$
		\item Events with scattering timescales exceeding 10 ms at 600 MHz.
		\item Events with $\mathrm{DM}_{\mathrm{NE2025}} > 100\,\mathrm{pc\,cm^{-3}}$.
		\item All subsequent bursts from each known repeating FRB source after its first detected burst. We cannot determine in advance which FRB sources in our sample will ultimately be identified as repeaters. To compare all sources on a common basis, we treat the first detected burst from each source as an "apparent one-off ". For known repeaters, we consider only the first detected burst from each source and exclude all subsequent bursts.
	\end{enumerate}
	After applying all selection criteria, we retain 1,607 bursts from Catalog~2 for analysis. We independently compile a sample of 158 FRBs with measured redshifts and exclude three sources. FRB 20200120E is excluded because its observed  $\mathrm{DM}$ is $< 100 \,\mathrm{pc\, cm^{-3}}$, for FRB 20230718A, the $\mathrm{DM_{ISM}}$ inferred from the Galactic plasma model NE2025 \citep{Ocker2026ApJ} exceeds the observed $\mathrm{DM}$, and FRB 20220319D is identified as an outlier by \cite{Cook2023ApJ}. The resulting sample comprises 155 precisely localized FRBs with redshift measurements (Table~\ref{tab:frbs155} in Appendix~\ref{sec:Appendix 1}), which we use to constrain the DM-related parameters in our Bayesian analysis \citep{Takahashi2026PASJ,Wang2026arXiv1}. To avoid double-counting in the joint likelihood, we exclude the 13 events that appear in both samples. Since the redshift sample is small and spectroscopically expensive, we remove these overlapping bursts from the CHIME subsample rather than from the redshift sample. This yields a final sample of 1,594 CHIME bursts for our main analysis. Simultaneously, we used injection data from \citet{2023Merryfield} to account for the instrumental selection effects of CHIME/FRB.
	
	Our analysis follows the framework of \citet{2023Shin} and \citet{2025Lei}. To model the observed number of FRBs in the two-dimensional $(F,\mathrm{DM})$ distribution, we adopt a logarithmic binned Poisson likelihood \citep{Baker+1984,Ivezi+2014,Zyla2020PTEP},
	\begin{eqnarray}
		\label{eqn:Poisson_likelihood}
		\mathrm{log}\mathcal{L}_\mathrm{1} = \sum_{ij} \left( {n}_{ij} \log(\zeta_{ij}) - \zeta_{ij} - \log({n}_{ij}!) \right),
	\end{eqnarray}
	where $n_{ij}$ and $\zeta_{ij}$ are the observed and model-predicted numbers of bursts in the \((i,j)\)th bin, respectively. To account for CHIME's selection effects, each detected injected burst m is assigned a weight $W(F,\mathrm{DM},\bm\Theta,\bm\lambda)$ that transforms the injected population into the candidate model.
	The weight assigned to the injected burst $m$ is expressed as
	\begin{eqnarray}
		\label{eqn:weight}
		W(F, \mathrm{DM}, \bm\Theta, \bm\lambda) = \frac{\Delta t f_{\mathrm{sky}}}{\epsilon_{\mathrm{inj}} N_{\mathrm{inj}}} \frac{R(F, \mathrm{DM}|\boldsymbol{\lambda})}{P_{\mathrm{inj}}(F) P_{\mathrm{inj}}(\mathrm{DM})} \frac{P_{\mathrm{fid}}(\bm\Theta)}{P_{\mathrm{inj}}(\bm\Theta)},\nonumber\\
	\end{eqnarray}
	where $\Delta t=1387.1$ days is the survey duration, $f_\mathrm{sky}=0.0277$ is the surviving sky fraction, $\epsilon_\mathrm {inj}=0.874$ is the injection efficiency, and $N_\mathrm {inj}=5\times10^6$ is the total number of injected events. Here, $\boldsymbol{\Theta}$ is a parameter set consisting of the intrinsic pulse width $\tau$ and the scattering broadening timescale $w$. Both $P_\mathrm {inj}$ and $P_\mathrm {fid}$ are described by log-normal distributions \citep{2021CHIME}. The theoretical fluence--DM distribution is given by
	\begin{equation}
		\label{eqn:rate_fdm_distr}
		R(F,\mathrm{DM}|\boldsymbol{\lambda}) =\int \mathrm{d}z\,R(F,z|\boldsymbol{\lambda}_1)P(\mathrm{DM}|z,\boldsymbol{\lambda}_2),
	\end{equation}
	where $R(F,z|\bm\lambda_1)$ represents the joint rate distribution of fluence and redshift, while $P(\dm|z,\bm\lambda_2)$ is the probability distribution of $\dm$ given the redshift. $\boldsymbol{\lambda}_1$ denotes the parameters of the energy and redshift distributions, whereas $\boldsymbol{\lambda}_2$ describes the distribution of DM.

	\subsection{Energy and Redshift Distribution Models}\label{sec:model_1}
	
	We consider the Schechter function and broken power-law model for the FRB energy distribution, following \citet{2025Lei}, focusing primarily on the Schechter function, which follows a power law with a high-energy exponential cutoff \citep{Schechter1976ApJ}
	\begin{eqnarray}
		\label{eqn:Schechter}
		P(E) \propto \left( \frac{E}{E_c} \right)^\gamma \exp\left( -\frac{E}{E_c} \right),
	\end{eqnarray}
	where $\gamma$ denotes the power-law index, and $E_c$ represents the characteristic cutoff energy. Here, we assume that $P(E)$ is independent of redshift. To account for this possibility, we also include a scenario where FRB energy evolves with redshift as $E \propto (1+z)^k$; here $k$ is the free evolution parameter to be measured from our data.
	
	To explore the potential redshift evolution of FRB populations, we consider several models for the redshift evolution of the intrinsic FRB volumetric event rate $\Phi(z)$. Our baseline model assumes that the FRB formation rate traces the SFH directly, such that the volumetric event rate is given by
	\begin{equation}
		\label{eqn:SFH}
		\Phi(z)=\frac{\Phi_0}{1+z}\frac{\mathrm{SFH}(z)}{\mathrm{SFH}(0)},
	\end{equation}
	where $\Phi_0$ denotes the local FRB volumetric rate at $z=0$, while $\mathrm{SFH}(z)$ represents the cosmic star formation rate adopted from \citet{Madau2014ARA&A}:
	\begin{equation}
		\label{eqn:SFH_function}
		\mathrm{SFH}(z)=1.0025738\,\frac{(1+z)^{2.7}}{1+(\frac{1+z}{2.9})^{5.6}}.
	\end{equation}

	An alternative approach, We consider a model of redshift-evolution that includes an additional factor, $(1+z)^\beta$, allowing for a redshift dependence beyond that predicted by the baseline SFH model,
	\begin{eqnarray}
		\label{eqn:SFH(z)_6}
		\Phi(z) = \frac{\Phi_0}{1+z} \frac{\mathrm{SFH}(z)}{\mathrm{SFH}(0)}(1+z)^\beta,
	\end{eqnarray}
	where $\beta$ is a free parameter that characterizes the additional evolution of the redshift.
	
	Finally, we consider a delayed SFH model motivated by progenitor channels associated with older stellar populations \citep{Bhardwaj2021ApJ,Kirsten2022Natur}. The delayed SFH is obtained by convolving the cosmic SFH with a delay-time distribution \(f(\tau)\):
	\begin{eqnarray}
		\label{eqn:SFH(z)_d1}
		\mathrm{SFH}_\mathrm{d}(z) &\propto \int_{z}^{\infty} \mathrm{SFH}(z') f\big(t(z') - t(z)\big) \frac{dt}{dz'} dz',
	\end{eqnarray}
	where $t(z)$ denotes the cosmic time at redshift $z$, and $f(\tau)$ represents the probability distribution of the corresponding delay times. The corresponding volumetric event rate model is given by
	\begin{eqnarray}
		\label{eqn:SFH(z)_d}
		\Phi(z) = \frac{\Phi_0}{1+z} \frac{\mathrm{SFH}_\mathrm{d}(z)}{\mathrm{SFH}_\mathrm{d}(0)},
	\end{eqnarray}
	Although all three delay-time models are considered in this work, we focus primarily on the model based on a log-normal delay model. For the delay model, we adopt a log-normal delay-time distribution with parameters $\overline\tau$ and $\sigma_\tau$. Because simultaneously fitting both parameters leads to a strong degeneracy and poor MCMC convergence, we fix  $\log(\tau_\sigma/\mathrm{Gyr})=0.3$ in the subsequent analysis \citep{2025Lei}.

	\subsection{The \texorpdfstring{$DM_{EG}$}{DM(EG)}--Redshift Relation}\label{sec:model_2}
	
	In the absence of direct redshift measurements for most FRBs, the dispersion measure ($\mathrm{DM}$) provides a practical statistical proxy for redshift. The observed dispersion measure $\mathrm{DM}_{\mathrm{obs}}$ comprises Galactic and extragalactic contributions \citep{Deng2014ApJ}:
	\begin{eqnarray}
		\label{eqn:DM_1}
		\mathrm{DM} = \mathrm{DM}_\mathrm{cosmic} + \mathrm{DM}_\mathrm{MW} + \mathrm{DM}_\mathrm{host},
	\end{eqnarray}
	where $\mathrm{DM}_\mathrm{MW}$ is the Milky Way contribution, consisting of contributions from the Milky Way interstellar medium ($\mathrm{DM}_\mathrm{ISM}$) and Milky Way halo ($\mathrm{DM}_\mathrm{halo}$). We adopt the Galactic plasma model NE2025 \citep{Ocker2026ApJ} to estimate $\mathrm{DM}_\mathrm{ISM}$, while $\mathrm{DM}_\mathrm{halo}$ is poorly constrained and hence we fit for it in our analysis. For the extragalactic contribution, we define $\mathrm{DM}_{\mathrm{EG}}=\mathrm{DM}_{\mathrm{cosmic}}+\mathrm{DM}_\mathrm{host}$, where $\mathrm{DM}_\mathrm {cosmic}$ is the contribution from the ionized intergalactic medium, and  $\mathrm{DM}_\mathrm {host}$ is the contribution associated with the FRB host galaxy.

	The cosmic dispersion measure at a given redshift is conventionally expressed in terms of the dimensionless quantity $\Delta_{\mathrm{DM}}$ as
	\begin{eqnarray}
		\label{eqn:DM_2}
		\mathrm{DM}_{\mathrm{cosmic}}=\Delta_{\mathrm{DM}}\left\langle \mathrm{DM}_{\mathrm{cosmic}} \right\rangle(z),
	\end{eqnarray}
	where $\Delta_{\mathrm{DM}}$ represents the cosmic dispersion measure normalized by its redshift-dependent mean, $\left\langle \mathrm{DM}_{\mathrm{cosmic}}\right\rangle(z)$. The latter is determined by the mean free-electron number density and the cosmological expansion history \citep{Ioka2003ApJ,Inoue2004MNRAS,Zheng2014ApJ}:
	\begin{eqnarray}
		\label{eqn:DM_3}
		\left\langle \mathrm{DM}_{\mathrm{cosmic}} \right\rangle(z)=\int_0^z\frac{c\,\bar{n}_e(z')\mathrm{d}z'}{H_0(1+z')^2\sqrt{\Omega_m(1+z')^3+\Omega_\Lambda}}.\nonumber\\
	\end{eqnarray}
	Here, $\bar{n}_e(z')$ denotes the mean free-electron number density at redshift $z'$, $c$ is the speed of light, $H_0$ is the Hubble constant, and $\Omega_m$ and $\Omega_\Lambda$ are the present-day density parameters for matter and the cosmological constant, respectively. We adopt the cosmological parameter values from \citet{PlanckA&A}.
	
	The conditional probability density of $\mathrm{DM}_{\mathrm{cosmic}}$ at fixed redshift is related to that of $\Delta_{\mathrm{DM}}$ via the corresponding change of variables:
	\begin{eqnarray}
		\label{eqn:DM_4}
		P\!\left(\mathrm{DM}_{\mathrm{cosmic}} \mid z\right)=\frac{P\!\left(\Delta_{\mathrm{DM}} \mid z\right)}{\left\langle \mathrm{DM}_{\mathrm{cosmic}} \right\rangle(z)}.
	\end{eqnarray}
	The probability density of the normalized cosmic dispersion measure is described by
	\begin{eqnarray}
		\label{eqn:DM_5}
		P\!\left(\Delta_{\mathrm{DM}} \mid z\right)=\kappa\,\Delta_{\mathrm{DM}}^{-B}\exp\!\left[-\frac{\left(\Delta_{\mathrm{DM}}^{-A}-C_0\right)^2}{2A^2\sigma_{\mathrm{DM}}^2}\right],
	\end{eqnarray}
	where $A=3, B=3$, the coefficient $\kappa$ ensures normalization of the probability density, while $C_0$ is determined by the requirement $\left\langle \Delta_{\mathrm{DM}} \right\rangle=1$. The redshift dependence of the scatter parameter is expressed as $\sigma_{\mathrm{DM}}=\mathcal F z^{-1/2}$, where $\mathcal F$ is treated as a free parameter controlling the amplitude of the scatter in the normalized cosmic dispersion measure.

	Following \citet{Macquart2020Natur}, $\mathrm{DM}_{\mathrm{host}}$ is generally modeled as obeying a log-normal distribution. Its probability density can therefore be written as
	\begin{eqnarray}
		\label{eqn:DM2host}
		P(\mathrm{DM}'_\mathrm{host}) = \frac{1}{\mathrm{DM}'_\mathrm{host}} \frac{1}{\sigma_\mathrm{host}\sqrt{2\pi}} e^{-\frac{\left(\log\mathrm{DM}'_\mathrm{host}-\mu_\mathrm{host}\right)^2}{2\sigma^2_\mathrm{host}}},\nonumber\\
	\end{eqnarray}
	where $\mu_{\mathrm{host}}$ and $\sigma_{\mathrm{host}}$ denote the mean and standard deviation of the log-normal distribution, respectively. To account for the cosmological redshift effect, we correct the host galaxy contribution according to $\mathrm{DM}_{\mathrm{host}}=\mathrm{DM}'_{\mathrm{host}}/(1+z) $.
	
	The probability distribution of the extragalactic contribution, $P(\mathrm{DM}_{\mathrm{EG}}|z)$, can then be obtained by convolving $P(\mathrm{DM}_{\mathrm{cosmic}}|\mathcal F,z)$ with \(P(\mathrm{DM}_{\mathrm{host}}|\mu_{\mathrm{host}},\sigma_{\mathrm{host}},z)\), as given below:
	\begin{equation}
		\label{eqn:DM2host1}
		\begin{split}
			P(\mathrm{DM}_\mathrm{EG}|z)&= \int d\mathrm{DM}_\mathrm{cosmic}\,P\big(\mathrm{DM}_\mathrm{host} = \mathrm{DM}_\mathrm{EG}\\
			&\quad - \mathrm{DM}_\mathrm{cosmic} \,\big|\mu_{\mathrm{host}}, \sigma_{\mathrm{host}},z\big)\\
			&\quad \times P(\mathrm{DM}_\mathrm{cosmic}|\mathcal F,z).
		\end{split}
	\end{equation}
	To further constrain fluctuations $\mathcal F$ in the cosmic dispersion measure, Galactic halo $\mathrm{DM}_{\mathrm{halo}}$, and the host galaxy $\mathrm{DM}$ distribution, we augment the original FRB catalog likelihood with an additional likelihood constructed from a subsample of FRBs with measured redshifts. For $N$ FRBs with known redshifts, the total DM log-likelihood is
	\begin{eqnarray}
		\label{eqn:DM2host2}
		\log\mathcal L_\mathrm {2}=\sum_{i=1}^{N}\log P\left(\mathrm{DM}_{\mathrm{obs},i}\mid \mu_\mathrm{host},\sigma_\mathrm{host}, \mathcal F,\mathrm{DM}_\mathrm{halo},z_i\right).\nonumber\\
	\end{eqnarray}
	where $N$ denotes the total number of FRBs with measured redshifts, which are summarised in Table~\ref{tab:frbs155}. In this work, the likelihood used for parameter inference is constructed as the product of the logarithmic binned Poisson likelihood for the FRB catalog and the logarithmic $\mathrm{DM}$ likelihood for the subsample with measured redshifts. Assuming that the two non-overlapping samples are conditionally independent, the total likelihood is given by
	\begin{eqnarray}
		\label{eqn:likelihood1}
		\mathrm{log}\mathcal{L_\mathrm{tot}} = \mathrm{log}\mathcal{L_\mathrm{1}}+\mathrm{log}\mathcal{L_\mathrm{2}}
	\end{eqnarray}
	We carry out Bayesian parameter inference using a sample of 155 localized FRBs with securely measured redshifts.

	\begin{table*}[t]
		\caption[Best-fit parameters for different models.]%
		{\centering Best-fit parameters for different models.}
		\label{tab:param_results_1}
		\centering
		\begingroup
		\scriptsize
		\setlength{\tabcolsep}{6pt}
		\begin{tabular}{l*{11}{c}}
			\hline\hline
			Redshift model & Evolution & $\log\Phi_0$ & $\gamma$
			& $\log E_\mathrm{c}$ & $\alpha$
			& $\log\mu_\mathrm{host}$ & $\log\sigma_\mathrm{host}$
			& $\log\bar{\tau}$ & $\mathcal{F}$
			& $\mathrm{DM}_\mathrm{halo}$ & $\Delta\mathrm{BIC}$ \\
			$\Phi(z)\propto$ & parameter & & & & & & & & & & \\
			\hline
			\noalign{\smallskip}
			\multicolumn{12}{c}{\textbf{Schechter function}} \\
			\noalign{\smallskip}
			
			$\mathrm{SFH}(z)$
			& --
			& $5.10^{+0.06}_{-0.07}$
			& $-1.84^{+0.07}_{-0.06}$
			& $41.83^{+0.14}_{-0.13}$
			& $-1.78^{+0.17}_{-0.17}$
			& $2.15^{+0.06}_{-0.07}$
			& $0.42^{+0.05}_{-0.04}$
			& --
			& $0.55^{+0.18}_{-0.12}$
			& $32^{+9}_{-12}$
			& $0$ (reference) \\
			
			$\mathrm{SFH}_{\mathrm{d_L}}(z)$\tablefootmark{a}
			& --
			& $5.09^{+0.06}_{-0.07}$
			& $-1.88^{+0.07}_{-0.06}$
			& $41.87^{+0.14}_{-0.14}$
			& $-1.63^{+0.20}_{-0.20}$
			& $2.13^{+0.07}_{-0.07}$
			& $0.43^{+0.05}_{-0.05}$
			& $0.13^{+0.11}_{-0.09}$\tablefootmark{b}
			& $0.56^{+0.18}_{-0.12}$
			& $34^{+9}_{-11}$
			& $9.51$ \\
			
			$\mathrm{SFH}(z)(1+z)^{\beta}$
			& $\beta=-0.73^{+0.52}_{-0.54}$
			& $5.11^{+0.07}_{-0.07}$
			& $-1.78^{+0.10}_{-0.08}$
			& $41.71^{+0.17}_{-0.16}$
			& $-1.46^{+0.28}_{-0.28}$
			& $2.16^{+0.06}_{-0.07}$
			& $0.42^{+0.05}_{-0.04}$
			& --
			& $0.50^{+0.17}_{-0.11}$
			& $30^{+10}_{-12}$
			& $6.48$ \\
			\hline
			\noalign{\smallskip}
			\multicolumn{12}{c}{%
				\textbf{FRB energy evolves with redshift ($E\propto(1+z)^k$)}} \\
			\noalign{\smallskip}
			
			$\mathrm{SFH}(z)$
			& $k=-0.61^{+0.74}_{-0.81}$
			& $5.10^{+0.06}_{-0.07}$
			& $-1.87^{+0.07}_{-0.07}$
			& $41.99^{+0.29}_{-0.23}$
			& $-1.62^{+0.27}_{-0.27}$
			& $2.14^{+0.07}_{-0.07}$
			& $0.42^{+0.05}_{-0.05}$
			& --
			& $0.55^{+0.18}_{-0.12}$
			& $33^{+9}_{-12}$
			& $7.95$ \\
			\hline
		\end{tabular}
		\endgroup
		
		\tablefoot{%
			The reported values are posterior medians, with uncertainties given by
			the central 68\% credible intervals. All logarithms are base 10.
			Before taking logarithms, $\Phi_0$, $E_\mathrm{c}$,
			$\mu_\mathrm{host}$, and $\bar{\tau}$ are expressed in
			$\mathrm{Gpc}^{-3}\,\mathrm{yr}^{-1}$, $\mathrm{erg}$,
			$\mathrm{pc}\,\mathrm{cm}^{-3}$, and $\mathrm{Gyr}$, respectively.
			The parameter $\sigma_\mathrm{host}$ is the dimensionless
			multiplicative scatter of the log-normal host-DM distribution.
			$\mathrm{DM}_\mathrm{halo}$ is reported in $\mathrm{pc}\,\mathrm{cm}^{-3}$.
			\par
			\textsuperscript{\normalfont\itshape a}\
				$\mathrm{SFH}_{\mathrm{d_L}}(z)$ denotes the log-normal delay model.
				We fix $\log(\sigma_\tau/\mathrm{Gyr})=0.3$.
				\par
				\textsuperscript{\normalfont\itshape b}\
					The MCMC chains for the delay-time parameter did not converge.
				}
			\end{table*}

			\section{Results} \label{sec:Results}
			Table~\ref{tab:param_results_1} summarizes the posterior constraints on the model parameters and the model comparison statistics for the scenarios considered in this work. We quantify the relative performance of the models using the Bayesian information criterion (BIC; \citealt{Schwarz1978AnSta}), defined relative to the reference model as
			\begin{eqnarray}
				\label{eqn:BIC}
				\Delta\mathrm{BIC}=\mathrm{BIC}_\mathrm{model}-\mathrm{BIC}_\mathrm{reference}.
			\end{eqnarray}
			The model with the lowest BIC is adopted as the reference. The comparison shows that a Schechter energy function combined with an SFH tracing event rate history provides the best description of the data among the models considered.

			Under this preferred model, we obtain a power-law index of $\gamma=-1.84^{+0.07}_{-0.06}$, a characteristic cutoff energy of $\log(E_c/\mathrm{erg})=41.83^{+0.14}_{-0.13}$, and a local volumetric event rate of $\log(\Phi_0/\mathrm{Gpc}^{-3}\mathrm{yr}^{-1})=5.10^{+0.06}_{-0.07}$. The host galaxy DM distribution is constrained to $\log(\mu_\mathrm{host}/\mathrm{pc~cm^{-3}})=2.15^{+0.06}_{-0.07}$ and $\log(\sigma_\mathrm{host}/\mathrm{pc~cm^{-3}})=0.42^{+0.05}_{-0.04}$, while the fluence--energy relation yields $\alpha=-1.78^{+0.17}_{-0.17}$. We also constrain the amplitude of the cosmic DM scatter to $\mathcal{F}=0.55^{+0.18}_{-0.12}$ and infer $\mathrm{DM}_\mathrm{halo}=32^{+9}_{-12}\ \mathrm{pc~cm^{-3}}$. These results are broadly consistent with those obtained from CHIME/FRB Catalog~1 in our previous study \citep{2025Lei,2025A&A...698A.127M}. The broken power-law energy function is disfavored by the BIC, and its high-energy index remains poorly constrained, with convergence difficulties similar to those encountered in \citet{2025Lei}.
			
			We also examine alternative prescriptions for the redshift evolution of the FRB event rate. Introducing an additional $(1+z)^\beta$ term yields $\beta=-0.73^{+0.52}_{-0.54}$, with $\Delta\mathrm{BIC}=6.48$ relative to the reference model. The posterior does not favor positive additional evolution, and the BIC indicates that this extra parameter does not improve the description of the data sufficiently to justify its inclusion. Allowing the characteristic energy to evolve as $E\propto(1+z)^k$ gives $k=-0.61^{+0.74}_{-0.81}$ and $\Delta\mathrm{BIC}=7.95$, providing no significant evidence for energy evolution. For the delayed-SFH model,  we obtain a one-sided 95\% upper limit of $\log(\bar\tau/\mathrm{Gyr})<0.31$.

\begin{figure*}[t]
				\centering
				\includegraphics[width=0.49\linewidth]{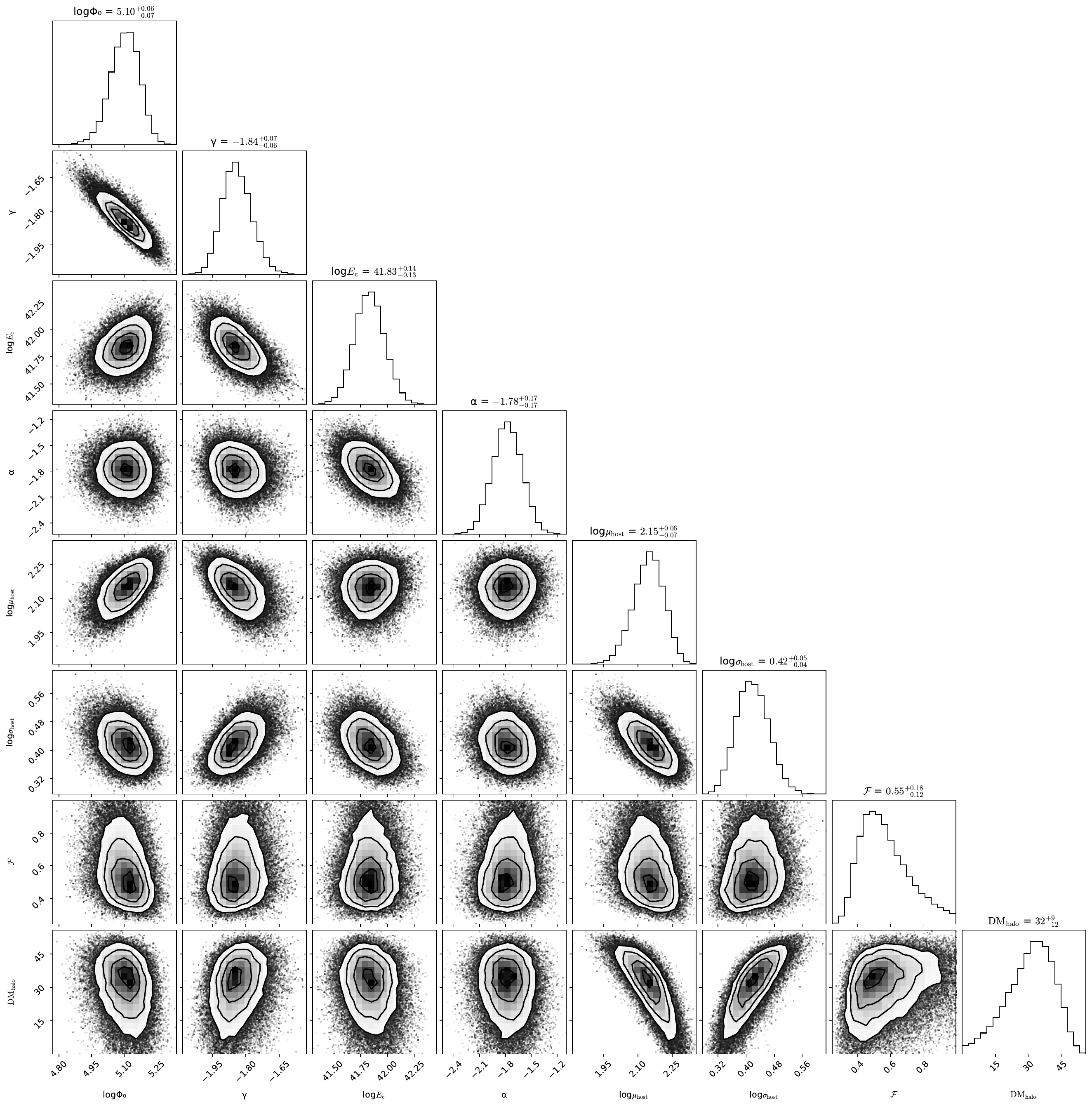}%
				\includegraphics[width=0.49\linewidth]{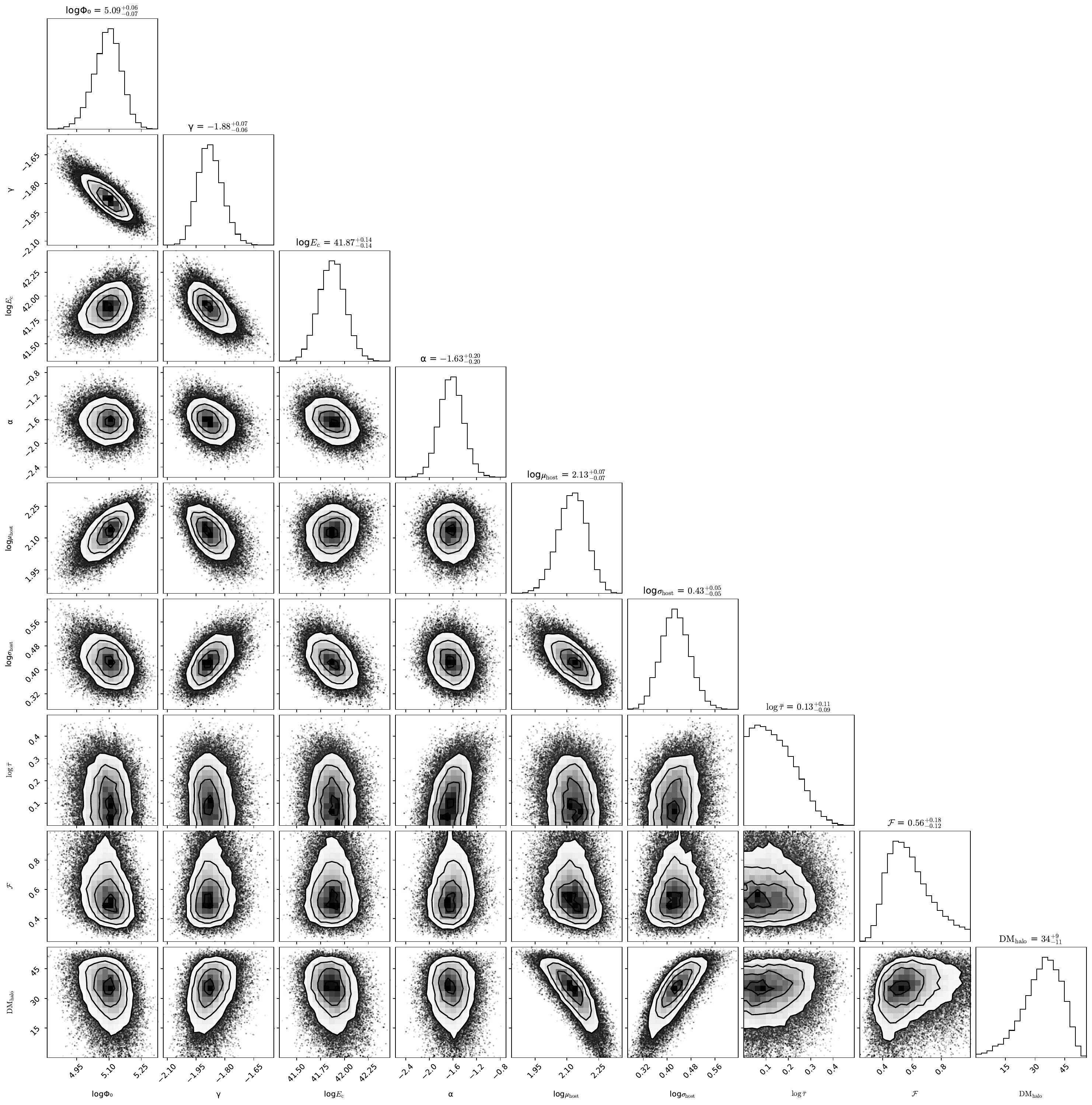}
				\includegraphics[width=0.49\linewidth]{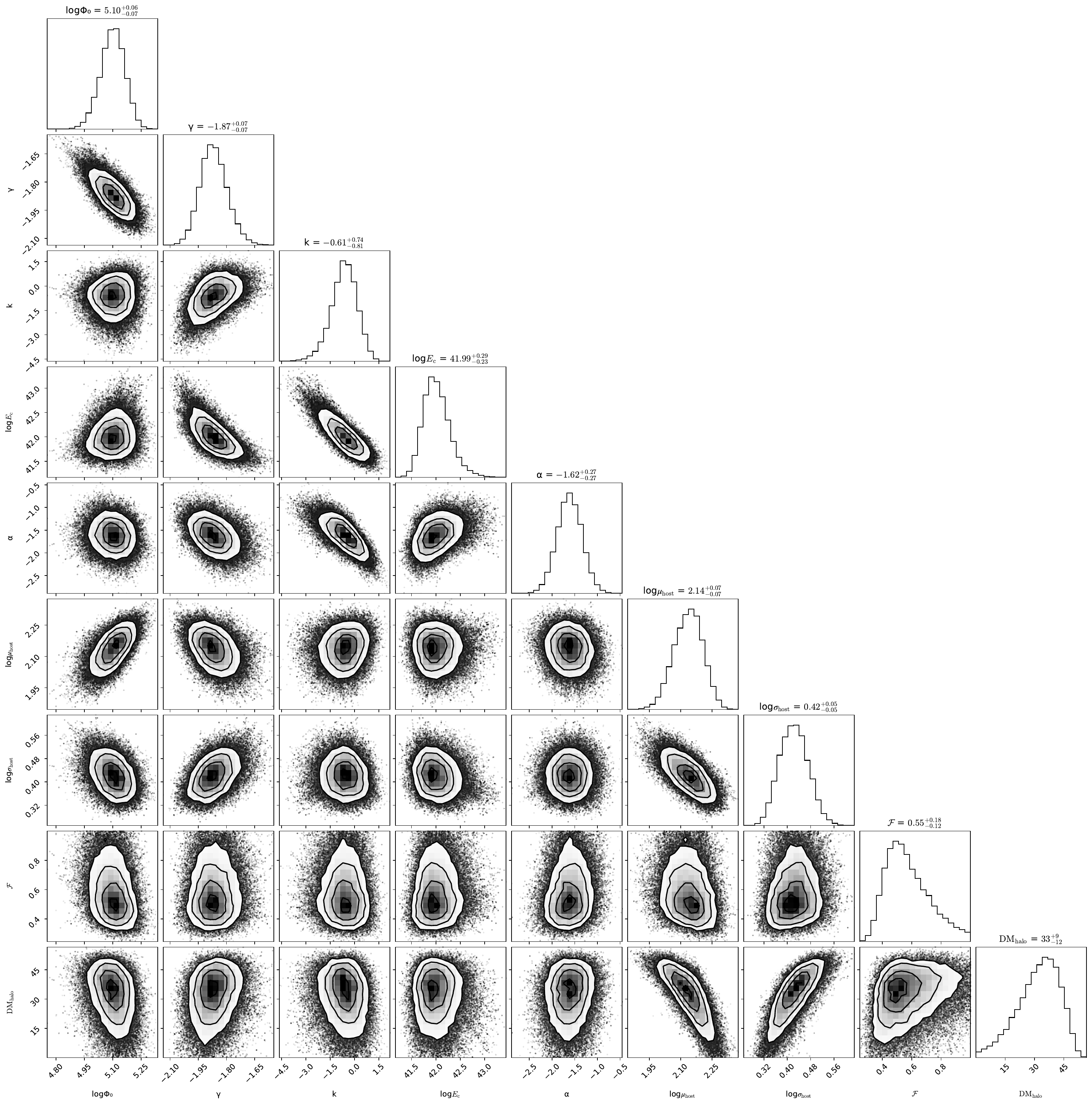}%
				\includegraphics[width=0.49\linewidth]{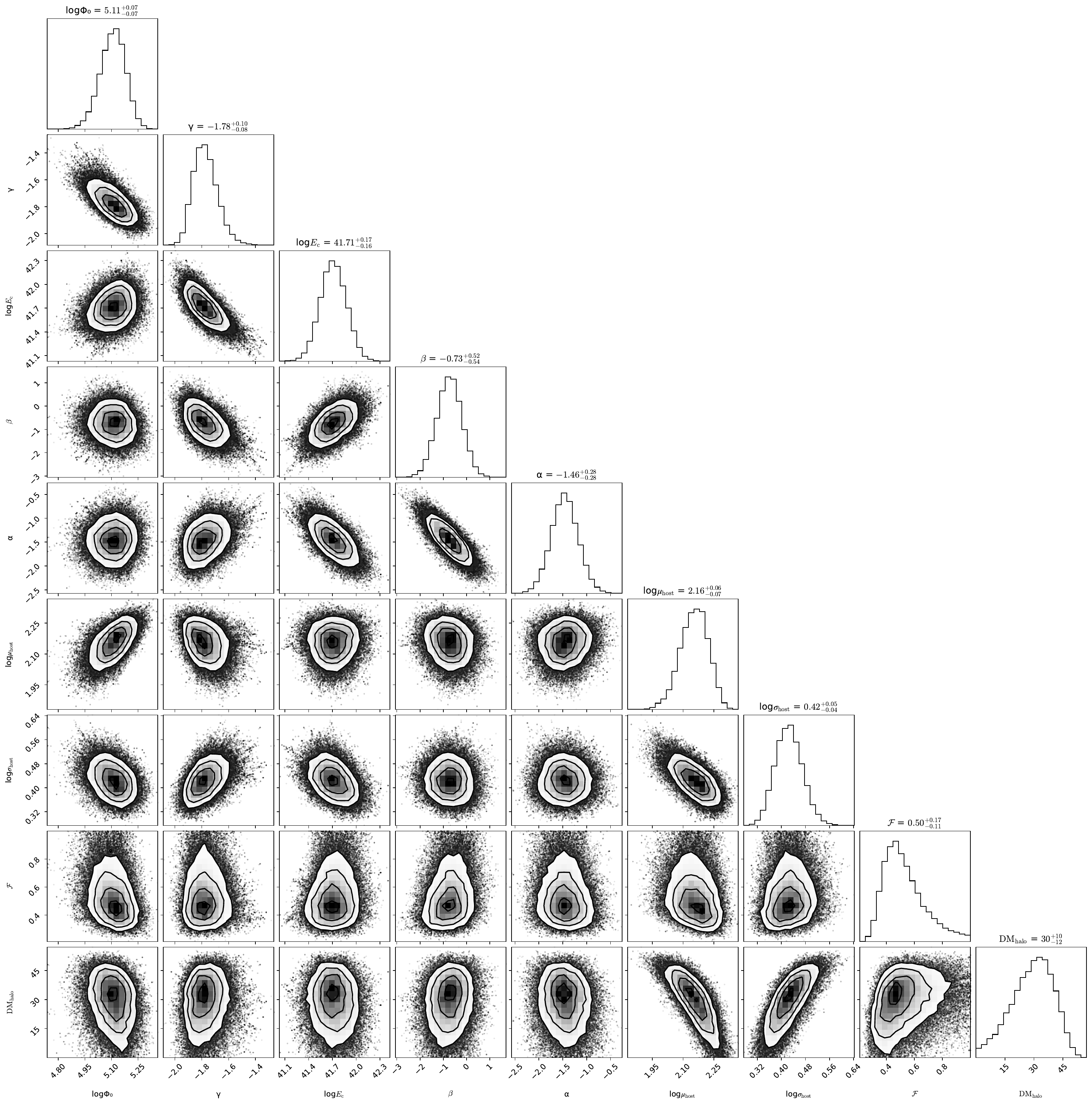}
				\caption{Corner plot of the results of the MCMC run for Schechter function.
					Left panel(top): redshift model $\Phi(z)\propto\sfr(z)$; right panel (top): log-normal delay model.
					Left panel (bottom): energy evolves with redshift($E\propto(1+z)^k$), redshift model $\Phi(z)\propto\sfr(z)$; right panel (bottom): redshift model $\Phi(z)\propto \sfr(z)(1+z)^{\beta}$.\label{fig:MCMC1}}
			\end{figure*}

			The host galaxy DM parameters remain consistent across the different redshift evolution models, with no appreciable shifts in their posterior constraints. This stability is noteworthy given the coupling between the host galaxy DM distribution and the inferred population parameters, particularly the energy function slope. The localized sample therefore provides complementary information on the DM decomposition that is incorporated into the joint population inference, rather than simply adding an independent constraint on the Galactic halo contribution. The corresponding joint posterior distributions are shown in Fig.~\ref{fig:MCMC1}.
			
\begin{figure}[t]
				\centering
				\includegraphics[width=\linewidth]{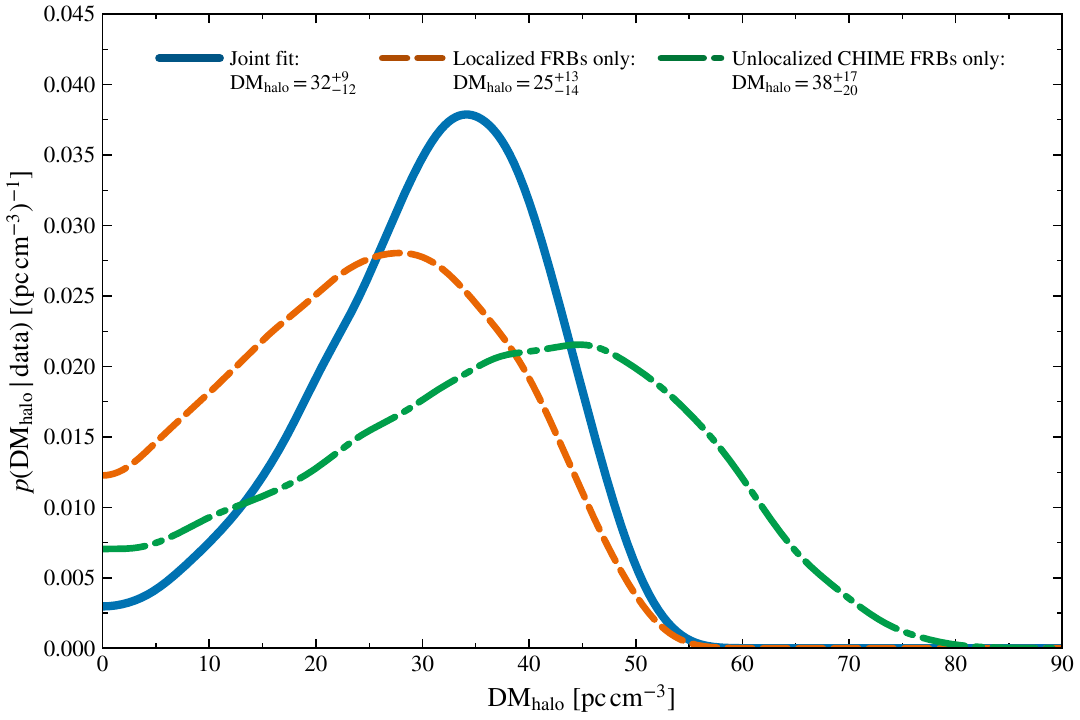}
				\caption{Posterior distributions of the Milky Way halo dispersion measure, $\mathrm{DM}_{\rm halo}$, for the joint fit (blue solid curve), the sample of FRBs with measured redshifts (orange dashed curve), and the CHIME sample without individual redshift measurements (green dash-dotted curve). The corresponding constraints are $\mathrm{DM}_{\rm halo}=32^{+9}_{-12}\ \mathrm{pc\,cm^{-3}}$, $25^{+13}_{-14}\ \mathrm{pc\,cm^{-3}}$, and $38^{+17}_{-20}\ \mathrm{pc\,cm^{-3}}$, respectively.  Their individually consistent constraints and the narrower posterior from the joint fit illustrate the complementary information provided by the two datasets.}
				\label{fig:DM_halo}
			\end{figure}

			Figure~\ref{fig:DM_halo} compares the posterior distributions of $\mathrm{DM}_\mathrm{halo}$ obtained from the CHIME sample without individual redshift measurements, the sample of FRBs with measured redshifts, and their joint analysis. The redshift known sample yields $\mathrm{DM}_\mathrm{halo}=25^{+13}_{-14}\ \mathrm{pc~cm^{-3}}$, while the CHIME sample gives $\mathrm{DM}_\mathrm{halo}=38^{+17}_{-20}\ \mathrm{pc~cm^{-3}}$. Although their central values differ, the two estimates are consistent within their uncertainties. Combining the two likelihoods yields $\mathrm{DM}_\mathrm{halo}=32^{+9}_{-12}\ \mathrm{pc~cm^{-3}}$, with a narrower posterior than either individual constraint. The two samples probe the halo contribution through complementary observables: the CHIME sample constrains it through the fluence--DM distribution integrated over the underlying redshift distribution, whereas the redshift known sample constrains it through the DM--redshift relation, while also providing information on the host galaxy DM distribution and cosmic DM scatter.

			\section{Discussion} \label{sec:Discussion}
			\subsection{The Energy Function and Cosmic Evolution}
			Our analysis of CHIME/FRB Catalog~2 favors a Schechter energy function and an event rate history that follows the cosmic SFH. The inferred energy function parameters, $\gamma=-1.84^{+0.07}_{-0.06}$ and $\log(E_{\rm c}/\mathrm{erg})=41.83^{+0.14}_{-0.13}$, are consistent with those obtained from Catalog~1 in our previous study \citep{2025Lei}. The preference for a Schechter function over a broken power-law model, together with the agreement between the two catalog analyses, indicates that the inferred energy distribution remains stable as the sample size increases substantially.

			We find no significant evidence for redshift evolution of the characteristic burst energy. The additional energy evolution parameter is constrained to $k=-0.61^{+0.74}_{-0.81}$, with the BIC favoring the model without energy evolution. This result differs from the strong positive evolution reported by \citet{Dong2026ApJ}, who obtained $E\propto(1+z)^{6.38}$ using the Lynden-Bell $C^-$ method. It is broadly consistent with \citet{ZhangZhang2026}, who found no significant energy--redshift correlation, although they reported a steepening of the inferred energy distribution toward higher energies. An important consideration in these comparisons is the coupling between energy and rate evolution. The assumed redshift dependence of the event rate affects the redshift distribution of detected bursts and, in turn, the inferred energy distribution. Our constraint on $k$ is obtained within the adopted event rate prescription and should therefore be interpreted in this context.

			For the event rate evolution, the SFH tracing model is preferred among the prescriptions considered, consistent with our Catalog~1 analysis \citep{2025Lei}. Neither an additional $(1+z)^\beta$ term nor a delayed component is required by the data. Recent studies using Catalog~2 have also investigated the cosmic evolution of the FRB population, with differing conclusions about the preferred rate history \citep{2026arXiv261128334J,Dong2026ApJ,ZhangZhang2026,Du2026arXiv}. In particular, \citet{2026arXiv261128334J} obtained a rate evolution index of $n=0.5^{+0.4}_{-0.4}$ relative to the cosmic SFH, consistent within uncertainties with a rate that traces the SFH. Other studies have reported a declining rate toward higher redshifts or favored delayed and multi-channel models. These differences reflect, in part, the choices of population parameterization, observables, and treatments of selection effects, as we have analyzed in our previous  work \citep{2025Lei}. Within the framework considered here, the Catalog~2 data favor an event rate that follows the cosmic SFH, without requiring additional evolution or a substantial delay.

			The role of fluence related information in constraining FRB rate evolution was also investigated by \citet{2026arXiv261133906J}. Using the S/N--DM forward modeling framework developed by \cite{2023Shin}, which is also adopted in our analysis, they found that the inferred FRB rate closely follows the cosmic SFH, whereas their DM-only analysis yielded substantial delays for both Catalogs~1 and~2. They attributed this discrepancy to potential systematic biases in the mapping between fluence and S/N, arguing that the two quantities are not linearly correlated in the injection data. However, the forward modeling framework does not require a one to one or linear correspondence between fluence and S/N. Rather, the injection simulations are used to predict the detected S/N--DM distribution by accounting for the instrumental response and the effects of burst properties on detectability. Consequently, the absence of a simple linear S/N--fluence relation does not, by itself, imply a systematic bias in this framework. The relevant issue is whether the injection simulations adequately capture the properties of real FRBs and the associated detection response. However, a systematic assessment of this issue is beyond the scope of the present work.

			The inclusion of 155 FRBs with measured redshifts provides complementary constraints on the DM components along FRB sightlines. For the CHIME sample without individual redshift measurements, the observed fluence--DM distribution is modeled by integrating over the underlying redshift distribution. Consequently, the inferred host galaxy DM distribution is coupled to the population parameters. In particular, variations in the host DM distribution affect the inferred energy-function slope $\gamma$ (see Fig.~\ref{fig:MCMC1}), which is itself coupled to the local event rate normalization. The redshift known sample provides an additional constraint through the DM--redshift relation, helping to determine the host galaxy DM distribution and the cosmic DM scatter. Through the joint treatment of the DM components, these constraints also influence the population inference, even though the redshift known sample does not directly enter the energy function and event rate fit.

			\subsection{Constraints on the Galactic Halo Dispersion Measure}
			Our joint analysis yields $\mathrm{DM}_{\rm halo}=32^{+9}_{-12}\ \mathrm{pc~cm^{-3}}$ for the Milky Way halo contribution. When analyzed separately, the redshift known sample and the CHIME sample without individual redshift measurements yield $\mathrm{DM}_{\rm halo}=25^{+13}_{-14}$ and $38^{+17}_{-20}\ \mathrm{pc~cm^{-3}}$, respectively (see Fig.~\ref{fig:DM_halo}). The two constraints are consistent within their uncertainties, and their combination produces a narrower posterior distribution. This improvement reflects the complementary information provided by the two samples. The CHIME sample constrains the halo contribution through the observed fluence--DM distribution, modeled by integrating over the underlying redshift distribution, whereas the redshift-known sample provides constraints through the DM--redshift relation. Their joint analysis simultaneously constrains $\mathrm{DM}_{\rm halo}$ and the host galaxy DM distribution.
			
			Several previous studies have investigated the Galactic halo DM using different observational approaches. \citet{Cook2023ApJ} analyzed 93 high-Galactic-latitude ($|b|>30^\circ$), low-DM FRBs from CHIME/FRB. By exploiting the gap in the DM distribution between Galactic pulsars and extragalactic FRBs, they derived upper limits of $\mathrm{DM}_\mathrm{halo}\leq52$--$111\ \mathrm{pc~cm^{-3}}$ using four envelope estimators. This approach does not require redshift measurements, but the resulting limits are based on the lower envelope of the observed DM distribution and may be sensitive to the sightlines included in the sample. \citet{Hoffmann2026PASA} instead performed an MCMC analysis within a $z\mathrm{DM}$ framework using 98 high-Galactic-latitude ($|b|>20^\circ$) FRBs, including 32 with measured redshifts. By simultaneously fitting $\mathrm{DM}_\mathrm{halo}$ and nuisance parameters describing the host galaxy DM distribution, luminosity function, and cosmic evolution, they obtained $\mathrm{DM}_\mathrm{halo}=68^{+27}_{-24}\ \mathrm{pc~cm^{-3}}$. Their inferred value is higher than ours,  although the two results are broadly comparable given their uncertainties. 
			An alternative approach was adopted by \citet{Ravi2025AJ}, who used the nearby FRB 20220319D, for which the cosmological DM contribution is expected to be small, to investigate the Galactic ISM contribution along its sightline. Using the nearby pulsar PSR J0231+7026 as a conservative lower limit on the ISM DM, they derived $\mathrm{DM}_{\rm CGM}<47.3\ \mathrm{pc~cm^{-3}}$. This constraint complements population based estimates by probing the DM contribution along an individual sightline. Its interpretation, however, depends on the Galactic ISM contribution toward FRB 20220319D, which lies at a relatively low Galactic latitude ($b\approx+9^\circ$), where uncertainties in Galactic ISM models can be substantial.

			Our result is also consistent with estimates based on other astrophysical tracers. Using X-ray observations, \citet{Yamasaki2020ApJ} obtained a halo DM range of $30$--$245\ \mathrm{pc~cm^{-3}}$, while \citet{Anderson2010ApJ} estimated $\mathrm{DM}_{\rm halo}=23\ \mathrm{pc~cm^{-3}}$ using pulsars in the Large and Small Magellanic Clouds. These estimations are consistent with our result within the uncertainties. However, the extent to which the Magellanic Clouds reside within the Milky Way halo remains uncertain \citep{Ravi2025AJ}, making the interpretation of their pulsar based estimate as a constraint on the full Galactic halo contribution less straightforward. Taken together, these studies provide complementary constraints on the Galactic halo from FRB populations, individual sightlines, and other astrophysical tracers. Our analysis adds a population based estimate that incorporates the host galaxy and cosmic DM contributions within a unified framework.

			\section{Summary} \label{sec:Summary}
			In this work, we investigate the energy distribution and cosmic evolution of FRBs using the second CHIME/FRB catalog, combining 1,594 FRBs without individual redshift measurements with a complementary sample of 155 FRBs with known redshifts. By jointly modeling the FRB population and DM contributions, we systematically compare different prescriptions for the energy function and cosmic evolution. We find that a Schechter function is preferred over a broken power-law model, with a power-law index of $\gamma=-1.84^{+0.07}_{-0.06}$ and a characteristic cutoff energy of $E_{\rm c}=6.8^{+3.0}_{-2.0}\times10^{41}\ \mathrm{erg}$. The corresponding local volumetric event rate is $\Phi_0=1.3^{+0.2}_{-0.2}\times10^5\ \mathrm{Gpc}^{-3}\mathrm{yr}^{-1}$ for bursts with $E>10^{39}\ \mathrm{erg}$. 
			Among the cosmic evolution models considered, an event rate history tracing the cosmic star-formation history provides the best description of the data. We find no significant evidence for additional rate evolution, a substantial delay relative to the SFH, or evolution of the characteristic burst energy with redshift. The preference for an SFH tracing event rate is consistent with a population associated with young stellar environments, although the cosmic rate history alone cannot uniquely determine the FRB progenitors.
			An important outcome of our analysis is the constraint on the Milky Way halo contribution, $\mathrm{DM}_\mathrm{halo}=32^{+9}_{-12}\ \mathrm{pc\,cm^{-3}}$. The characteristic host galaxy DM scale is also constrained to $\mu_\mathrm{host}=142^{+21}_{-21}\ \mathrm{pc\,cm^{-3}}$. 
			These results are consistent with those inferred from the first CHIME/FRB catalog, indicating that the population properties remain robust with the substantially enlarged sample.

			\begin{acknowledgements}
				This work is supported by the National Natural Science Foundation of China (grant Nos. 12203013, and 12494575).
			\end{acknowledgements}
			
			\bibliographystyle{aa}
			\bibliography{references}

			\begin{appendix}
				\onecolumn
				\renewcommand\thetable{\arabic{table}}%
				\section{List of localized FRBs}\label{sec:Appendix 1}
				\setcounter{table}{1}
				Table~\ref{tab:frbs155} lists the sample of localized FRBs adopted in this work.

				{\small
					\settowidth{\LTcapwidth}{\textbf{Table~A.1.}\space
						List of 155 localized FRBs: Name, observed DM, redshift, and reference.}
					\begin{longtable}{@{}lccp{0.52\textwidth}@{}}
						\caption{List of 155 localized FRBs: Name, observed DM, redshift, and reference.}
						\label{tab:frbs155}\\
						\hline\hline
						FRB & $\mathrm{DM}_{\mathrm{obs}}$ (pc cm$^{-3}$) & Redshift & Reference \\
						\hline
						\endfirsthead
						\caption[]{continued.}\\
						\hline\hline
						FRB & $\mathrm{DM}_{\mathrm{obs}}$ (pc cm$^{-3}$) & Redshift & Reference \\
						\hline
						\endhead
						\hline
						\endfoot
						FRB 20121102A & 557 & 0.1927 & \citet{Chatterjee2017Natur} \\
						FRB 20150418A & 776.2 & 0.492 & \citet{Keane2016Natur} \\
						FRB 20171020A & 114.1 & 0.0087 & \citet{Mahony2018ApJ,Lee-Waddell2023PASA} \\
						FRB 20180301A & 536 & 0.3305 & \citet{Bhandari2022AJ}\\
						FRB 20180814A & 189.4 & 0.06835 & \citet{Michilli2023ApJ} \\
						FRB 20180916B & 348.8 & 0.0337 & \citet{Marcote2020Natur} \\
						FRB 20180924B & 362.16 & 0.3214 & \citet{Bannister2019Sci} \\
						FRB 20181030A & 103.5 & 0.0039 & \citet{Bhardwaj2021ApJ24B} \\
						FRB 20181112A & 589 & 0.4755 & \citet{Prochaska2019Sci} \\
						FRB 20181119A & 366.10 & 0.26064 &  \citet{Prochaska2025zndo} \\
						FRB 20181220A & 209.4 & 0.02746 & \citet{Bhardwaj2024ApJ} \\
						FRB 20181223C & 112.5 & 0.03024 & \citet{Bhardwaj2024ApJ} \\
						FRB 20190102C & 364.55 & 0.2913 & \citet{Macquart2020Natur} \\
						FRB 20190110C & 221.6 & 0.12244 & \citet{Ibik2024ApJ} \\
						FRB 20190303A & 222.4 & 0.064 & \citet{Michilli2023ApJ} \\
						FRB 20190417A & 1378.90 & 0.12817 & \citet{Moroianu2026ApJ}\\
						FRB 20190418A & 184.5 & 0.07132 & \citet{Bhardwaj2024ApJ} \\
						FRB 20190425A & 128.2 & 0.03122 & \citet{Bhardwaj2024ApJ} \\
						FRB 20190520B & 1204.7 & 0.241 & \citet{Niu2022Natur} \\
						FRB 20190523A & 760.8 & 0.66 & \citet{Ravi2019Natur} \\
						FRB 20190608B & 340.05 & 0.1178 & \citet{Macquart2020Natur} \\
						FRB 20190611B & 321.4 & 0.3778 & \citet{Macquart2020Natur} \\
						FRB 20190614D & 959.2 & 0.6 & \citet{Law2020ApJ} \\
						FRB 20190711A & 592.6 & 0.5217 & \citet{Macquart2020Natur} \\
						FRB 20190714A & 504.13 & 0.2365 & \citet{Heintz2020ApJ} \\
						FRB 20191001A & 507.9 & 0.234 & \citet{Heintz2020ApJ} \\
						FRB 20191106C & 332.2 & 0.10775 & \citet{Ibik2024ApJ} \\
						FRB 20191228A & 297.5 & 0.2432 & \citet{Bhandari2022AJ} \\
						FRB 20200223B & 201.8 & 0.0602 & \citet{Ibik2024ApJ} \\
						FRB 20200430A & 380.25 & 0.1608 & \citet{Heintz2020ApJ} \\
						FRB 20200723B & 244.05 & 0.0085 & \citet{Shin2025ApJ} \\
						FRB 20200906A & 577.8 & 0.3688 & \citet{Bhandari2022AJ} \\
						FRB 20201123A & 433.55 & 0.0507 & \citet{Rajwade2022MNRAS} \\
						FRB 20201124A & 413.52 & 0.0979 & \citet{Fong2021ApJ} \\
						FRB 20210117A & 729.1 & 0.214 & \citet{Bhandari2023ApJ} \\
						FRB 20210320C & 384.8 & 0.2797 & \citet{James2022MNRAS}; \citet{Gordon2023ApJ} \\
						FRB 20210405I & 566.43 & 0.066 & \citet{Driessen2024MNRAS} \\
						FRB 20210410D & 578.78 & 0.1415 & \citet{Caleb2023MNRAS}; \citet{Gordon2023ApJ} \\
						FRB 20210603A & 500.15 & 0.1772 & \citet{Cassanelli2024NatAs}\\
						FRB 20210807D & 251.9 & 0.1293 & \citet{James2022MNRAS}; \citet{Gordon2023ApJ} \\
						FRB 20211127I & 234.83 & 0.0469 & \citet{James2022MNRAS}; \citet{Gordon2023ApJ} \\
						FRB 20211203C & 636.2 & 0.3439 & \citet{James2022MNRAS}; \citet{Gordon2023ApJ} \\
						FRB 20211212A & 206 & 0.0707 & \citet{James2022MNRAS}; \citet{Gordon2023ApJ} \\
						FRB 20220105A & 583 & 0.2785 & \citet{Gordon2023ApJ} \\
						FRB 20220204A & 612.2 & 0.4 & \citet{Connor2025NatAs}; \citet{Sharma2024Natur} \\
						FRB 20220207C & 262.38 & 0.04304 & \citet{Law2024ApJ} \\
						FRB 20220208A & 437 & 0.351 & \citet{Connor2025NatAs}; \citet{Sharma2024Natur} \\
						FRB 20220222C & 1071.2 & 0.853 & \citet{Pastor-Marazuela2026MNRAS} \\
						FRB 20220224C & 1140.2 & 0.6271 & \citet{Pastor-Marazuela2026MNRAS} \\
						FRB 20220307B & 499.27 & 0.248123 & \citet{Law2024ApJ} \\
						FRB 20220310F & 462.24 & 0.477958 & \citet{Law2024ApJ} \\
						FRB 20220330D & 468.1 & 0.3714 & \citet{Connor2025NatAs}; \citet{Sharma2024Natur} \\
						FRB 20220418A & 623.25 & 0.622 & \citet{Law2024ApJ} \\
						FRB 20220501C & 449.5 & 0.381 & \citet{Shannon2025PASA} \\
						FRB 20220506D & 396.97 & 0.30039 & \citet{Law2024ApJ} \\
						FRB 20220509G & 269.53 & 0.0894 & \citet{Law2024ApJ} \\
						FRB 20220529A & 250.2 & 0.1839 & \citet{Li2026Sci}\\
						FRB 20220610A & 1458.15 & 1.016 & \citet{Ryder2023Sci} \\
						FRB 20220717A & 637.34 & 0.363 & \citet{Rajwade2024MNRAS} \\
						FRB 20220725A & 290.4 & 0.1926 & \citet{Shannon2025PASA} \\
						FRB 20220726A & 686.55 & 0.361 & \citet{Connor2025NatAs}; \citet{Sharma2024Natur} \\
						FRB 20220825A & 651.24 & 0.241397 & \citet{Law2024ApJ} \\
						FRB 20220831A & 1146.25 & 0.262 & \citet{Connor2025NatAs}; \citet{Sharma2024Natur} \\
						FRB 20220912A & 219.46 & 0.0771 & \citet{Ravi2023ApJ}; \citet{Zhang2023ApJ} \\
						FRB 20220914A & 631.28 & 0.1139 & \citet{Law2024ApJ} \\
						FRB 20220918A & 656.8 & 0.491 & \citet{Shannon2025PASA} \\
						FRB 20220920A & 314.99 & 0.158239 & \citet{Law2024ApJ} \\
						FRB 20221012A & 441.08 & 0.284669 & \citet{Law2024ApJ} \\
						FRB 20221022A & 116.84 & 0.0149 & \citet{Mckinven2025Natur} \\
						FRB 20221027A & 452.5 & 0.229 & \citet{Connor2025NatAs}; \citet{Sharma2024Natur} \\
						FRB 20221029A & 1391.05 & 0.975 & \citet{Connor2025NatAs}; \citet{Sharma2024Natur} \\
						FRB 20221101B & 490.7 & 0.2395 & \citet{Connor2025NatAs}; \citet{Sharma2024Natur} \\
						FRB 20221106A & 343.8 & 0.2044 & \citet{Shannon2025PASA} \\
						FRB 20221113A & 411.4 & 0.2505 & \citet{Connor2025NatAs}; \citet{Sharma2024Natur} \\
						FRB 20221116A & 640.6 & 0.2764 & \citet{Connor2025NatAs}; \citet{Sharma2024Natur} \\
						FRB 20221219A & 706.7 & 0.554 & \citet{Connor2025NatAs}; \citet{Sharma2024Natur} \\
						FRB 20230124A & 590.6 & 0.094 & \citet{Connor2025NatAs}; \citet{Sharma2024Natur} \\
						FRB 20230125D & 640.1 & 0.3265 & \citet{Pastor-Marazuela2026MNRAS} \\
						FRB 20230203A & 420.1 & 0.1464 & \citet{ChimeFrbCollaboration2025ApJS} \\
						FRB 20230216A & 828 & 0.531 & \citet{Connor2025NatAs}; \citet{Sharma2024Natur} \\
						FRB 20230222A & 706.1 & 0.1223 & \citet{ChimeFrbCollaboration2025ApJS} \\
						FRB 20230222B & 187.8 & 0.11 & \citet{ChimeFrbCollaboration2025ApJS} \\
						FRB 20230307A & 608.9 & 0.271 & \citet{Connor2025NatAs}; \citet{Sharma2024Natur} \\
						FRB 20230311A & 364.3 & 0.1918 & \citet{ChimeFrbCollaboration2025ApJS} \\
						FRB 20230501A & 532.5 & 0.301 & \citet{Connor2025NatAs}; \citet{Sharma2024Natur} \\
						FRB 20230506C & 772 & 0.3896 & \citet{Anna-Thomas2025ApJ} \\
						FRB 20230521B & 1342.9 & 1.354 & \citet{Connor2025NatAs}; \citet{Sharma2024Natur} \\
						FRB 20230526A & 361.4 & 0.157 & \citet{Shannon2025PASA} \\
						FRB 20230613A & 483.5 & 0.3923 & \citet{Pastor-Marazuela2026MNRAS} \\
						FRB 20230616A & 918.33 & 0.44850 & \citet{Prochaska2025zndo} \\
						FRB 20230626A & 451.2 & 0.327 & \citet{Connor2025NatAs}; \citet{Sharma2024Natur} \\
						FRB 20230628A & 345.15 & 0.1265 & \citet{Connor2025NatAs}; \citet{Sharma2024Natur} \\
						FRB 20230702A & 598.88 & 0.36580 & \citet{Prochaska2025zndo} \\
						FRB 20230703A & 291.3 & 0.1184 & \citet{ChimeFrbCollaboration2025ApJS} \\
						FRB 20230708A & 411.51 & 0.105 & \citet{Shannon2025PASA} \\
						FRB 20230712A & 586.96 & 0.4525 & \citet{Connor2025NatAs}; \citet{Sharma2024Natur} \\
						FRB 20230730A & 312.5 & 0.2115 & \citet{ChimeFrbCollaboration2025ApJS} \\
						FRB 20230808F & 653.2 & 0.3472 & \citet{Hanmer2025MNRAS} \\
						FRB 20230814B & 696.4 & 0.5535 & \citet{Connor2025NatAs}; \citet{Sharma2024Natur} \\
						FRB 20230828A & 377.28 & 0.62680 & \citet{Prochaska2025zndo} \\
						FRB 20230902A & 440.1 & 0.3619 & \citet{Shannon2025PASA} \\
						FRB 20230907D & 1030.8 & 0.4638 & \citet{Pastor-Marazuela2026MNRAS} \\
						FRB 20230918A & 365.96 & 0.06000 & \citet{Prochaska2025zndo} \\
						FRB 20230923A & 918.33 & 0.44450 & \citet{Prochaska2025zndo} \\
						FRB 20230926A & 222.8 & 0.0553 & \citet{ChimeFrbCollaboration2025ApJS} \\
						FRB 20230930A & 456 & 0.0925 & \citet{Anna-Thomas2025ApJ} \\
						FRB 20231005A & 189.4 & 0.0713 & \citet{ChimeFrbCollaboration2025ApJS} \\
						FRB 20231006B & 1252.30 & 0.47800 & \citet{Prochaska2025zndo} \\
						FRB 20231011A & 186.3 & 0.0783 & \citet{ChimeFrbCollaboration2025ApJS} \\
						FRB 20231017A & 344.2 & 0.245 & \citet{ChimeFrbCollaboration2025ApJS} \\
						FRB 20231020B & 952.2 & 0.4775 & \citet{Pastor-Marazuela2026MNRAS} \\
						FRB 20231025B & 368.7 & 0.3238 & \citet{ChimeFrbCollaboration2025ApJS} \\
						FRB 20231102A & 906.20 & 0.68780 & \citet{Prochaska2025zndo} \\
						FRB 20231120A & 438.9 & 0.0368 & \citet{Connor2025NatAs}; \citet{Sharma2024Natur} \\
						FRB 20231123A & 302.1 & 0.0729 & \citet{ChimeFrbCollaboration2025ApJS} \\
						FRB 20231123B & 396.7 & 0.2625 & \citet{Connor2025NatAs}; \citet{Sharma2024Natur} \\
						FRB 20231128A & 331.6 & 0.1079 & \citet{ChimeFrbCollaboration2025ApJS} \\
						FRB 20231201A & 169.4 & 0.1119 & \citet{ChimeFrbCollaboration2025ApJS} \\
						FRB 20231204A & 221 & 0.0644 & \citet{ChimeFrbCollaboration2025ApJS} \\
						FRB 20231206A & 457.7 & 0.0659 & \citet{ChimeFrbCollaboration2025ApJS} \\
						FRB 20231220A & 491.2 & 0.3355 & \citet{Connor2025NatAs}; \citet{Sharma2024Natur} \\
						FRB 20231223C & 165.8 & 0.1059 & \citet{ChimeFrbCollaboration2025ApJS} \\
						FRB 20231226A & 329.9 & 0.1569 & \citet{Shannon2025PASA} \\
						FRB 20231229A & 198.5 & 0.019 & \citet{ChimeFrbCollaboration2025ApJS} \\
						FRB 20231230A & 131.4 & 0.0298 & \citet{ChimeFrbCollaboration2025ApJS} \\
						FRB 20231230D & 676.50 & 0.50600 & \citet{Gordon2025ApJ} \\
						FRB 20240114A & 527.65 & 0.13 & \citet{Tian2024MNRAS} \\
						FRB 20240117B & 881.00 & 0.64300 & \citet{Gordon2025ApJ} \\
						FRB 20240119A & 483.1 & 0.37 & \citet{Connor2025NatAs}; \citet{Sharma2024Natur} \\
						FRB 20240123A & 1462 & 0.968 & \citet{Connor2025NatAs}; \citet{Sharma2024Natur} \\
						FRB 20240201A & 374.5 & 0.042729 & \citet{Shannon2025PASA} \\
						FRB 20240203C & 454.00 & 0.24260 & \citet{Gordon2025ApJ} \\
						FRB 20240209A & 176.57 & 0.1384 & \citet{Eftekhari2025ApJ} \\
						FRB 20240210A & 283.73 & 0.023686 & \citet{Shannon2025PASA} \\
						FRB 20240213A & 357.4 & 0.1185 & \citet{Connor2025NatAs}; \citet{Sharma2024Natur} \\
						FRB 20240215A & 549.5 & 0.21 & \citet{Connor2025NatAs}; \citet{Sharma2024Natur} \\
						FRB 20240229A & 491.15 & 0.287 & \citet{Connor2025NatAs}; \citet{Sharma2024Natur} \\
						FRB 20240304A & 652.6 & 0.2423 & \citet{Gordon2025ApJ}; \citet{Shannon2025PASA} \\
						FRB 20240304B & 2458.2 & 2.148 & \citet{Caleb2025arXiv250801648C} \\
						FRB 20240310A & 601.8 & 0.127 & \citet{Shannon2025PASA} \\
						FRB 20240312D & 333.80 & 0.04986 & \citet{Gordon2025ApJ} \\
						FRB 20240318A & 256.4 & 0.112 & \citet{Gordon2025ApJ}; \citet{Shannon2025PASA} \\
						FRB 20240525A & 491.60 & 0.32660 & \citet{Gordon2025ApJ} \\
						FRB 20240615B & 201.00 & 0.07300 & \citet{Gordon2025ApJ} \\
						FRB 20241027B & 320.00 & 0.33600 & \citet{Gordon2025ApJ} \\
						FRB 20241228A & 246.53 & 0.1614 & \citet{Curtin2026ApJ} \\
						FRB 20250206A & 207.12 & 0.11800 & \citet{Dong2026arXiv260928629D} \\
						FRB 20250227A & 156.60 & 0.03140 & \citet{Dong2026arXiv260928629D} \\
						FRB 20250316A & 161.82 & 0.0065 & \citet{Abbott2025ApJ} \\
						FRB 20250410E & 619.08 & 0.49800 &  \citet{Dong2026arXiv260928629D}\\
						FRB 20250507A & 212.64 & 0.12040 &  \citet{Dong2026arXiv260928629D} \\
						FRB 20250515A & 169.37 & 0.06250 &  \citet{Dong2026arXiv260928629D} \\
						FRB 20250613A & 174.60 & 0.09870 & \citet{Dial2026arXiv260700505D} \\
						FRB 20250704A & 356.45 & 0.11300 & \citet{Dong2026arXiv260928629D} \\
						FRB 20251130A & 977.00 & 0.41910 & \citet{Tian2025ATel17548}
						\\
					\end{longtable}
				}
			\end{appendix}
			
		\end{document}